# High-Pressure Structural Evolution, Thermodynamic Behavior, and Mechanical Properties of Be-Fe Intermetallics

Qi-Dong Hao[1,2], Hao Wang[1], Hong-Xing Song[1], Xiang-Rong Chen[3]*, Hua Y. Geng[1,4]*

[1] *National Key Laboratory of Shock Wave and Detonation Physics, Institute of Fluid Physics, China Academy of Engineering Physics, Mianyang, Sichuan 621900, P. R. China;*

[2] *School of Physics and Engineering, Henan University of Science and Technology, Luoyang, 471023, China*

[3] *College of Physics, Sichuan University, Chengdu 610065, P. R. China;*

[4] *HEDPS, Center for Applied Physics and Technology, and College of Engineering, Peking University, Beijing 100871, P. R. China.*

## Abstract

Beryllium (Be) are essential materials in advanced technologies due to their low density, high specific stiffness, and excellent thermal properties. As a common impurity and alloying element in Be, iron (Fe) not only forms a variety of intermetallics with Be but also significantly influences the physical properties of Be-based materials. In this work, crystal structure prediction combined with first-principles calculations was employed to systematically investigate the structural stability, thermodynamic properties, and mechanical behavior of Be-Fe intermetallics over the pressure range of 0-300 GPa. The results reveal a rich pressure-dependent phase diagram. Thermodynamic calculations show that Fe incorporation preserves the favorable thermal characteristics of Be while suppressing thermal expansion and improving high-temperature stability. In addition, Fe incorporation significantly enhances the mechanical rigidity and incompressibility of Be-based intermetallics, with Fe-rich phases exhibiting superior resistance to volume compression under extreme pressure conditions. These findings provide important theoretical guidance for the design of Be-based materials, deepen the understanding of the structure-property relationships of Be-Fe intermetallics, and highlight their potential applications under extreme conditions.

* *Corresponding authors. E-mail: s102genghy@caep.cn; xrchen@scu.edu.cn*

# Introduction

Beryllium (Be) is a lightweight metal characterized by its high specific stiffness, excellent thermal conductivity, and unique optical properties, making it an important structural material for aerospace and advanced engineering applications[1, 2, 3, 4, 5]. In addition, its low neutron absorption cross section and high neutron reflection capability have led to extensive use in nuclear reactors and radiation-related environments[6, 7, 8]. As modern engineering systems increasingly operate under extreme conditions involving high temperatures, high pressures, and complex coupled fields, greater demands are being placed on the structural stability and overall performance of materials[9]. Although pure Be exhibits several outstanding properties, its multifunctional performance under complex service conditions remains limited, motivating efforts to tailor and enhance its properties through alloying and compound formation[10, 11].

Alloying with metallic elements has long been regarded as an effective strategy for improving the performance of Be-based materials. For example, minor additions of Ti can significantly enhance the oxidation resistance of Be[12], Be-Al alloys exhibit improved machinability and reduced brittleness[13, 14, 15], while Be-Cu alloys possess high tensile strength[15, 16]. Among the various alloying elements, Fe is of particular interest because it can be introduced intentionally as a functional alloying component and is also commonly present as an impurity in Be materials[17, 18]. Early experimental studies revealed the existence of several ordered compounds in the Be-Fe system, including $Be_2Fe$ and $Be_5Fe$, together with a Be-rich phase whose crystal structure remained unresolved[19, 20, 21, 22, 23, 24]. The composition and structure of this phase have been debated for decades, with $Be_{12}Fe$, $Be_{11}Fe$, and $Be_{17}Fe_2$ proposed as possible structural candidates[20, 25, 26].

Recent theoretical investigations have further demonstrated that the Be-rich region may exhibit multiphase coexistence and that even a small amount of Fe can substantially reconstruct the electronic structure of Be. Such electronic reconstruction promotes the formation of intermetallics with diverse electronic characteristics, some of which display semiconducting behavior and promising thermoelectric performance[27, 28]. These findings stand in sharp contrast to the predominantly metallic nature traditionally associated with alloys.

The pronounced modification of the electronic structure is expected to influence other key properties of Be-based materials, including their thermal stability and mechanical rigidity[29]. However, previous studies have focused primarily on the crystal structures and electronic properties of Be-Fe intermetallics, while their thermodynamic stability and mechanical behavior remain far less understood. Moreover, materials operating in nuclear environments are subjected not only to high temperatures and irradiation but also to pressure effects arising from thermal gradients, defect evolution, irradiation-induced damage, and highspeed impact. These factors can significantly alter phase stability, chemical bonding, and mechanical properties. Despite their potential technological relevance, the high-pressure structural evolution and physical properties of Be-Fe intermetallics have received little attention.

In this work, we perform a systematic investigation of the Be-Fe system over a wide pressure range of 0-300 GPa by combining unbiased crystal structure prediction with first-principles calculations. Stable and metastable compounds are identified through extensive structure searches, revealing a remarkably rich pressure-dependent phase diagram. The stability ranges of the predicted phases are determined, and a first-order structural transition from a hexagonal phase to a cubic phase is identified in $Be_2Fe$ at approximately 73 GPa. Furthermore, the thermodynamic properties and elastic behavior of Be-Fe intermetallics are comprehensively examined under both ambient and high-pressure conditions. The present study not only advances the understanding of the structural stability and physical properties of the Be-Fe system but also provides theoretical guidance for the design and optimization of Be-based materials under extreme environments.

## Methods

The crystal structure search for the Be-Fe system was performed using the evolutionary algorithm implemented in the USPEX code[30, 31]. Variable-composition searches were carried out at pressures ranging from 0 to 300 GPa. The maximum cell size was set to 28 atoms per unit cell, and each search was evolved for up to 60 generations. To systematically explore pressure-dependent phase stability, independent searches were conducted at intervals of 50 GPa. In addition, particle-swarm optimization (PSO) searches implemented in the CALYPSO package[32, 33] were performed for the $Be_{11}Fe$, $Be_5Fe$, $Be_3Fe$, and $Be_2Fe$ compositions. Each search consisted of 30 generations with 30 structures generated per generation, allowing simulation cells containing up to four formula units.

All candidate structures were subsequently optimized using density functional theory (DFT) as implemented in the Vienna Ab initio Simulation Package (VASP)[34, 35]. Exchange-correlation effects were described by the Perdew-Burke-Ernzerhof (PBE) functional within the generalized gradient approximation (GGA)[36], while the projector augmented-wave (PAW) method was employed to treat the electron-ion interaction[37, [38]. The plane-wave kinetic-energy cutoff was set to 700 eV. Brillouin-zone integrations were performed using Γ-centered Monkhorst-Pack k-point meshes[39] with a reciprocal-space resolution of $2\pi \times 0.016$ $Å^{-1}$. Structural relaxations were continued until the residual atomic forces were less than 0.001 eV/Å, and the total-energy convergence criterion for self-consistent calculations was set to $10^{-7}$ eV/atom. Spin polarization was included in all calculations. For all Be-Fe structures, including elemental *bcc* Fe, the relative energies of nonmagnetic (NM), ferromagnetic (FM), and representative antiferromagnetic (AFM) configurations were periodically compared at 50 GPa intervals to determine the appropriate magnetic configuration for structural optimization and energy comparison. The formation enthalpy of a $Be_xFe_y$ compound was evaluated as

$$\Delta H = \frac{H(\mathrm{Be}_x\mathrm{Fe}_y) - xH(\mathrm{Be}) - yH(\mathrm{Fe})}{x + y}$$

where $H(\mathrm{Be_xFe_y})$, $H(\mathrm{Be})$, and $H(\mathrm{Fe})$ denote the enthalpies of the compound and the elemental reference phases at the corresponding pressure. In the pressure range considered, Be adopts the hexagonal close-packed (*hcp*) structure[40], whereas Fe crystallizes in the body-centered cubic (*bcc*) phase below 13 GPa and transforms to the *hcp* phase above 13 GPa[41]. Dynamical stability was examined using the finite-displacement method with VASP and Phonopy package[42] for structures located on or near the convex hull. 2×2×2 supercell was used for the finite-displacement calculations, and a 30×30×30 q-point mesh was employed for the phonon density of states. Phonon calculations were performed at 0 and 300 GPa.

Thermodynamic properties were evaluated within the quasi-harmonic approximation (QHA) using the Phonopy package. Eleven volumes, including the equilibrium volume at 0 K, were considered for each structure. The electronic contribution to the free energy was neglected. Elastic properties under both ambient and high-pressure conditions were calculated using the energy-strain method as implemented in the Myelas code[43]. Strains ranging from 0 to 0.018 with an interval of 0.003 were applied, while the same plane-wave cutoff energy and k-point sampling used in the structural optimizations were retained throughout the elastic calculations.

## Results

At ambient pressure, the stable and metastable phases of the Be-Fe system have been extensively investigated in previous experimental and theoretical studies[23, 26, 27]. Building upon these established results, the present work extends the exploration to high-pressure conditions and systematically examines the phase stability and structural evolution of the Be-Fe system in the pressure range of 0-300 GPa through unbiased crystal structure searches. In addition to the five previously reported stable compounds at ambient pressure ($Be_{11}Fe$, $Be_{17}Fe_2$, $Be_4Fe$, $Be_3Fe$, and $Be_2Fe$), and the four metastable phases $Be_{12}Fe$, $Be_5Fe$, BeFe, and $BeFe_2$ (Figure 1), we identified a previously unreported metastable $Be_6Fe$ phase with monoclinic *C2/c* symmetry (Figure 2). Although this phase lies slightly above the convex hull at low pressures, its relative stability continuously increases upon compression and it eventually becomes thermodynamically stable above approximately 185 GPa. The phase remains nonmagnetic throughout the pressure range investigated. In fact, except for $Be_{17}Fe_2$, $Be_2Fe$, and $BeFe_2$, which are described using the ferromagnetic spin configuration, all other Be-Fe structures considered in this work are nonmagnetic. This magnetic behavior originates from the distinctive electronic structure of Be-Fe intermetallics [27].

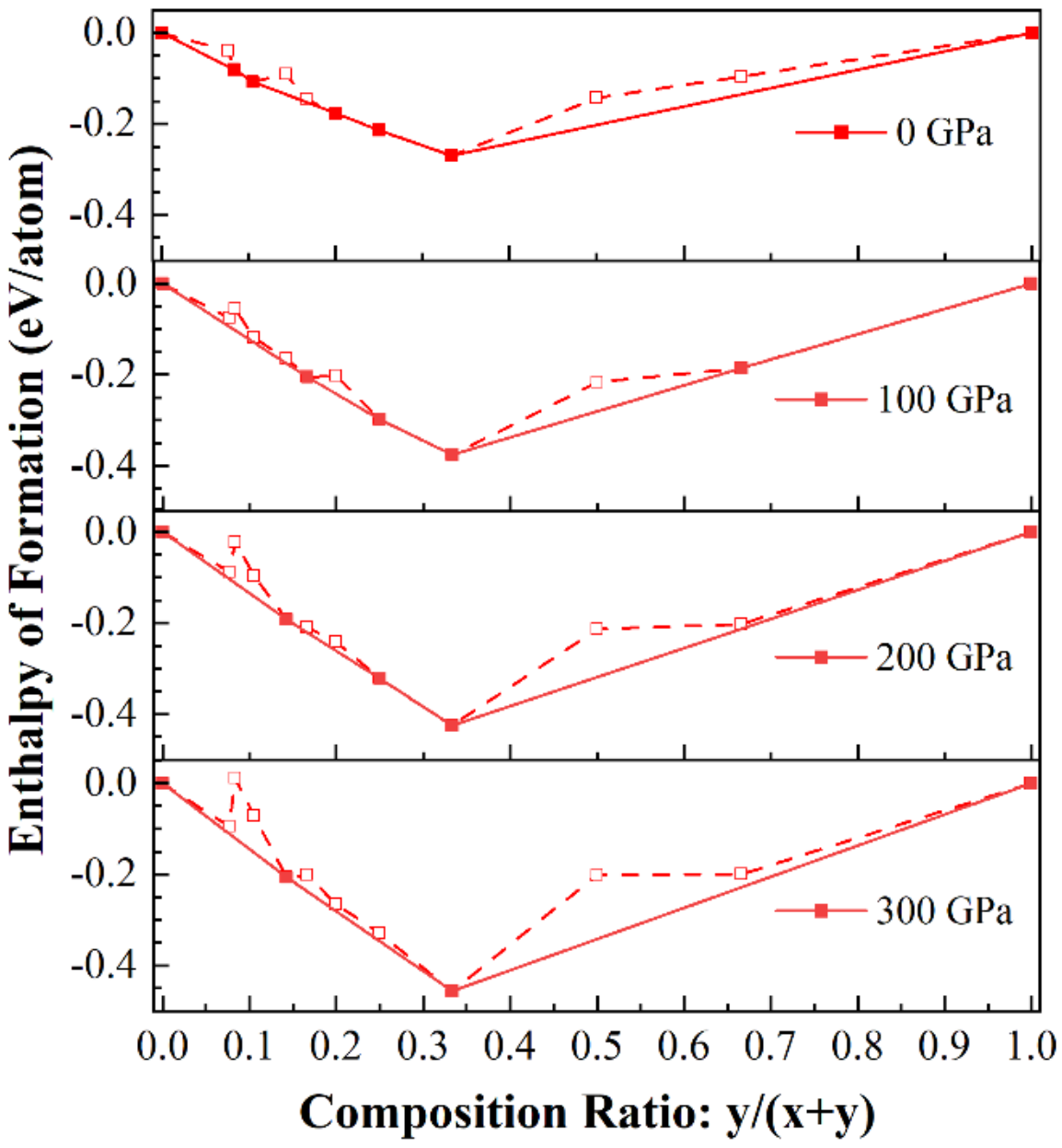

**Figure 1.** Formation enthalpies of $Be_xFe_y$ intermetallics relative to the elemental solids at 0-300 GPa. Thermodynamically stable phases are represented by solid squares connected by solid lines on the convex hull, whereas metastable phases are shown as open squares connected by dashed lines. From left to right, the compositions are $Be_{12}Fe$, $Be_{11}Fe$, $Be_{17}Fe_2$, $Be_6Fe$, $Be_5Fe$, $Be_4Fe$, $Be_3Fe$, $Be_2Fe$, BeFe, and $BeFe_2$.

The pressure-composition phase diagram shown in Figure 3 reveals a pronounced pressure-induced reorganization of phase stability throughout the Be-Fe system. Several Be-rich intermetallics that are stable at ambient pressure gradually lose their thermodynamic advantage under compression. For instance, $Be_{11}Fe$ and $Be_{17}Fe_2$ quickly move away from the convex hull and become metastable at elevated pressures.

In contrast, a number of metastable compounds are stabilized by pressure. $BeFe_2$ enters the convex hull between 29 and 153 GPa and becomes the only stable Fe-rich phase within this pressure interval. Similarly, $Be_5Fe$ and $Be_6Fe$ exhibit clear pressure-induced stabilization and remain thermodynamically stable within 12-176 GPa and 185-300 GPa, respectively. Although $Be_{12}Fe$ never reaches the convex hull over the entire pressure range investigated, its energy above the hull decreases continuously with increasing pressure. At 300 GPa, the energy difference is reduced to only ~0.008 eV $atom^{-1}$, substantially smaller than those of $Be_{11}Fe$ and $Be_{17}Fe_2$ at the same pressure. This result suggests that $Be_{12}Fe$ becomes increasingly competitive under compression and may represent the most promising Be-rich candidate phase at ultrahigh pressures.

To further evaluate phase stability, phonon calculations were performed for all structures located on or near the convex hull. The calculated phonon spectra at both 0 and 300 GPa show no imaginary modes, confirming their dynamical stability at the corresponding pressure boundaries (see Supplementary Information[44]). The only exception is $Be_{11}Fe$, whose formation enthalpy becomes positive above 278 GPa, indicating a loss of thermodynamic stability with respect to elemental Be and Fe. Apart from this case, all identified compounds simultaneously satisfy both thermodynamic and dynamical stability criteria throughout the investigated pressure range.

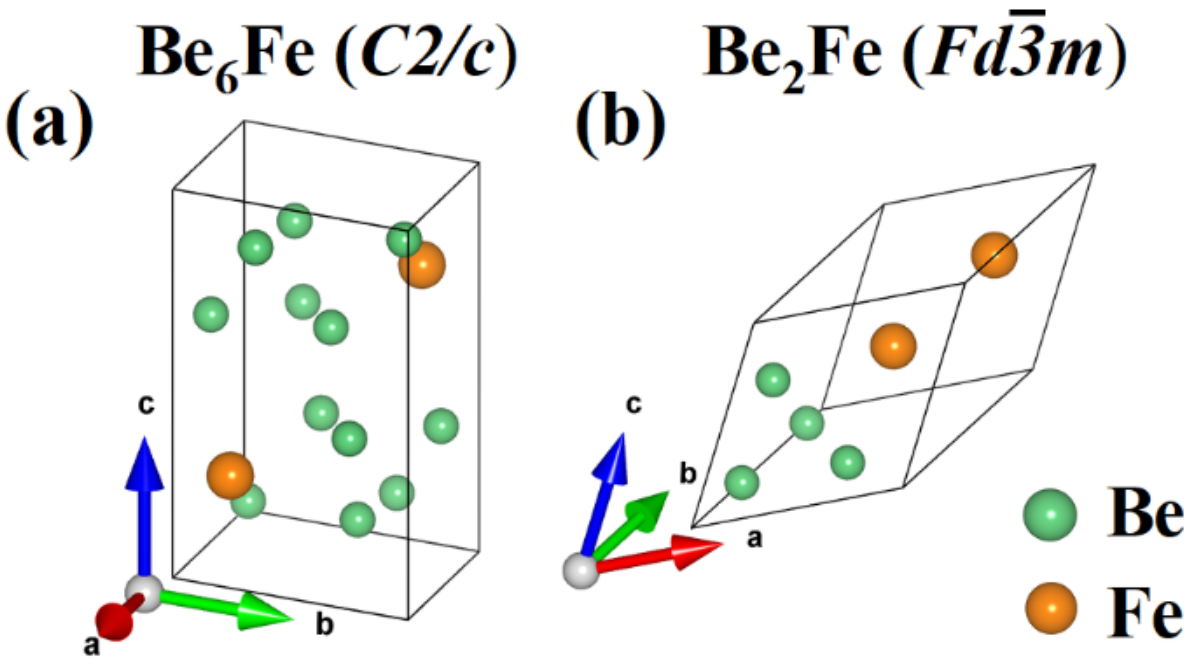

**Figure 2.** Crystal structures of $Be_6Fe$ ($C2/c$) and the high-pressure stable cubic phase of $Be_2Fe$ ($Fd\bar{3}m$). Crystal structures of the other Be-Fe intermetallics can be found in Reference[27].

Most Be-Fe intermetallics preserve their crystallographic topology upon compression and exhibit only continuous lattice contraction and bond shortening. This behavior indicates that the underlying Be-Fe bonding framework remains robust over a wide pressure range. However, $Be_2Fe$ represents a notable exception. Throughout the entire pressure range investigated, $Be_2Fe$ remains the deepest point on the convex hull, indicating the strongest thermodynamic driving force for formation among all Be-Fe intermetallics. At the same time, it is the only compound that undergoes a pronounced pressure-induced structural transition.

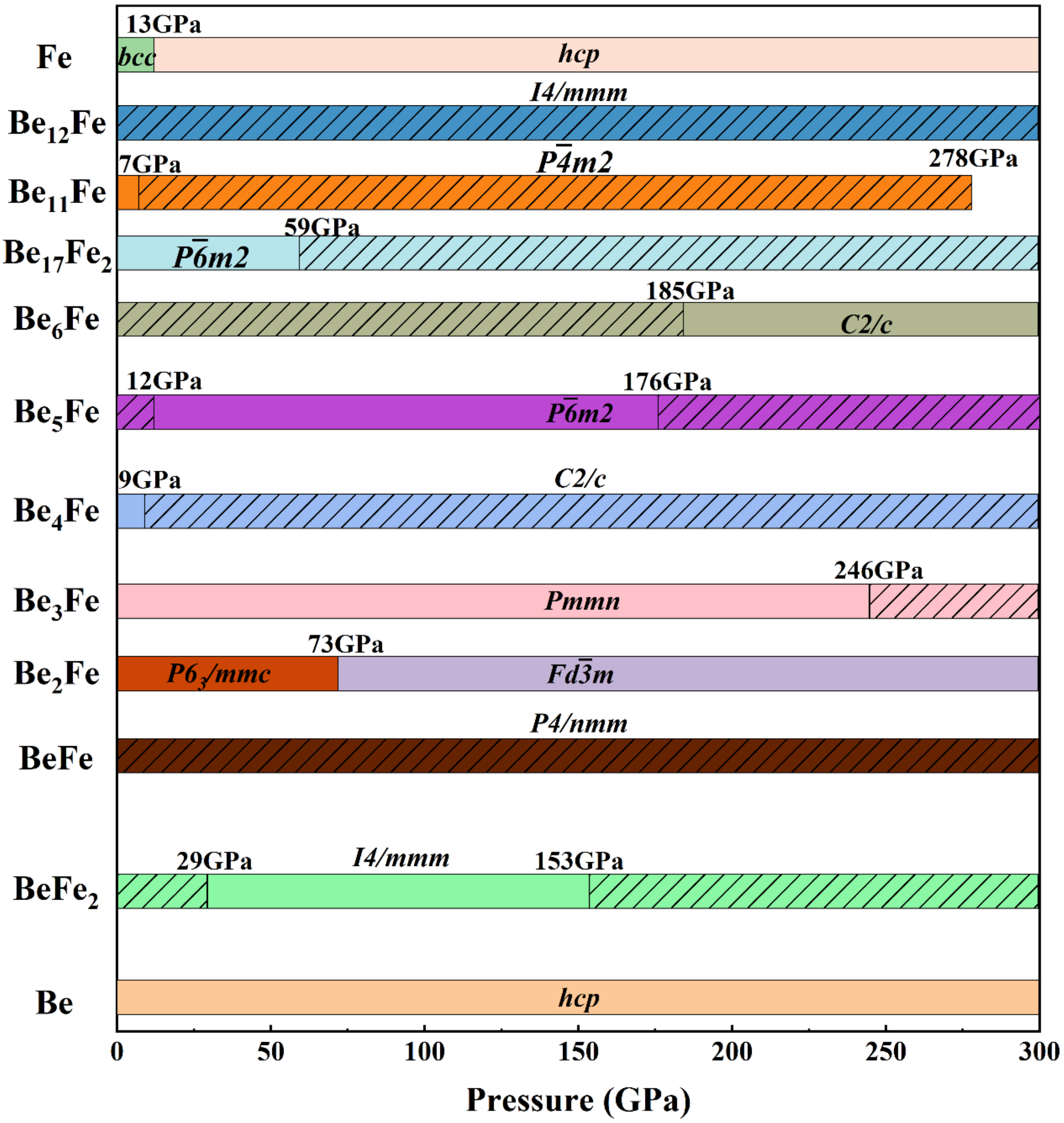

**Figure 3.** Pressure-composition phase diagram of the Be-Fe system. The hatched regions indicate pressure ranges where the corresponding phases are metastable.

At ambient pressure, $Be_2Fe$ crystallizes in the hexagonal $P6_3/mmc$ structure. With increasing pressure, the enthalpy difference($\Delta H$) between the $P6_3/mmc$ and $Fd\bar{3}m$ phases gradually decreases and eventually changes sign at approximately 73 GPa, indicating a pressure-induced structural transition to the cubic $Fd\bar{3}m$ phase. The transition is accompanied by a pronounced volume discontinuity, at the same pressure, providing clear evidence for the first-order nature of the transition. Compared with the low-pressure phase, the high-pressure $Fd\bar{3}m$ structure possesses a more densely packed three-dimensional coordination framework and a higher packing efficiency. Such a structural arrangement is energetically favored under compression because it reduces the volume-dependent contribution to the enthalpy (the PV term), thereby stabilizing the cubic phase at high pressures. The emergence of this pressure-driven transition highlights the unique structural adaptability of $Be_2Fe$ relative to other Be-Fe intermetallics and further emphasizes its exceptional thermodynamic stability throughout the entire pressure range considered.

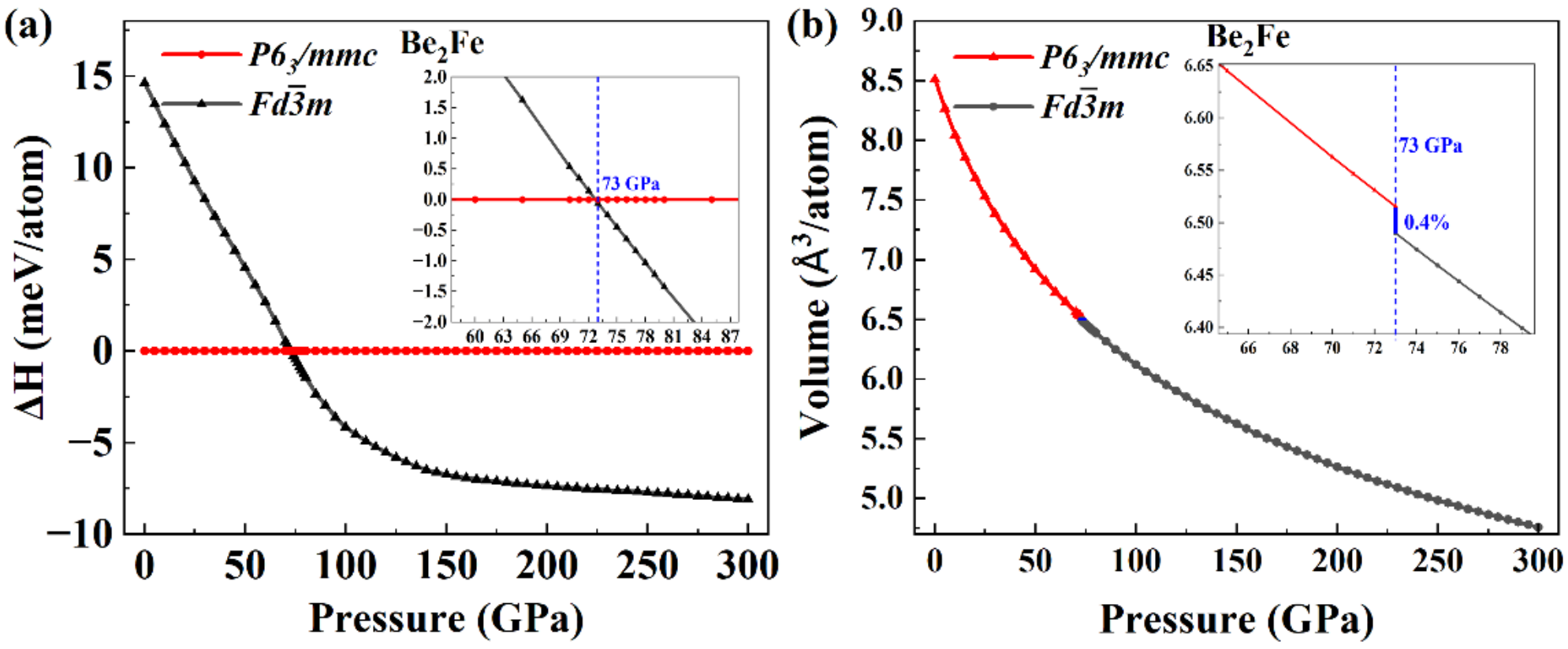

**Figure 4.** (a) Enthalpy difference between the $Fd\bar{3}m$ and $P6_3/mmc$ phases of $Be_2Fe$, $\Delta H=H(Fd\bar{3}m)-H(P6_3/mmc)$. (b) Pressure dependence of the volumes of the $Fd\bar{3}m$ and $P6_3/mmc$ phases of $Be_2Fe$.

Previous studies have revealed pronounced charge transfer in Be-Fe intermetallics, where Be acts as an electron donor while Fe exhibits an unusual anionic character[27]. Such charge redistribution indicates that the bonding in Be-Fe intermetallics deviates from the free-electron metallic bonding typical of simple metals and instead possesses a certain degree of polarity and directional hybridization. Combined with the large mass difference between Be and Fe, this distinctive bonding environment leads to a clear separation of vibrational states. As shown in Figure. 5, the projected phonon density of states demonstrates that the high-frequency region is dominated by Be vibrations, whereas the low-frequency modes mainly originate from Fe atoms.

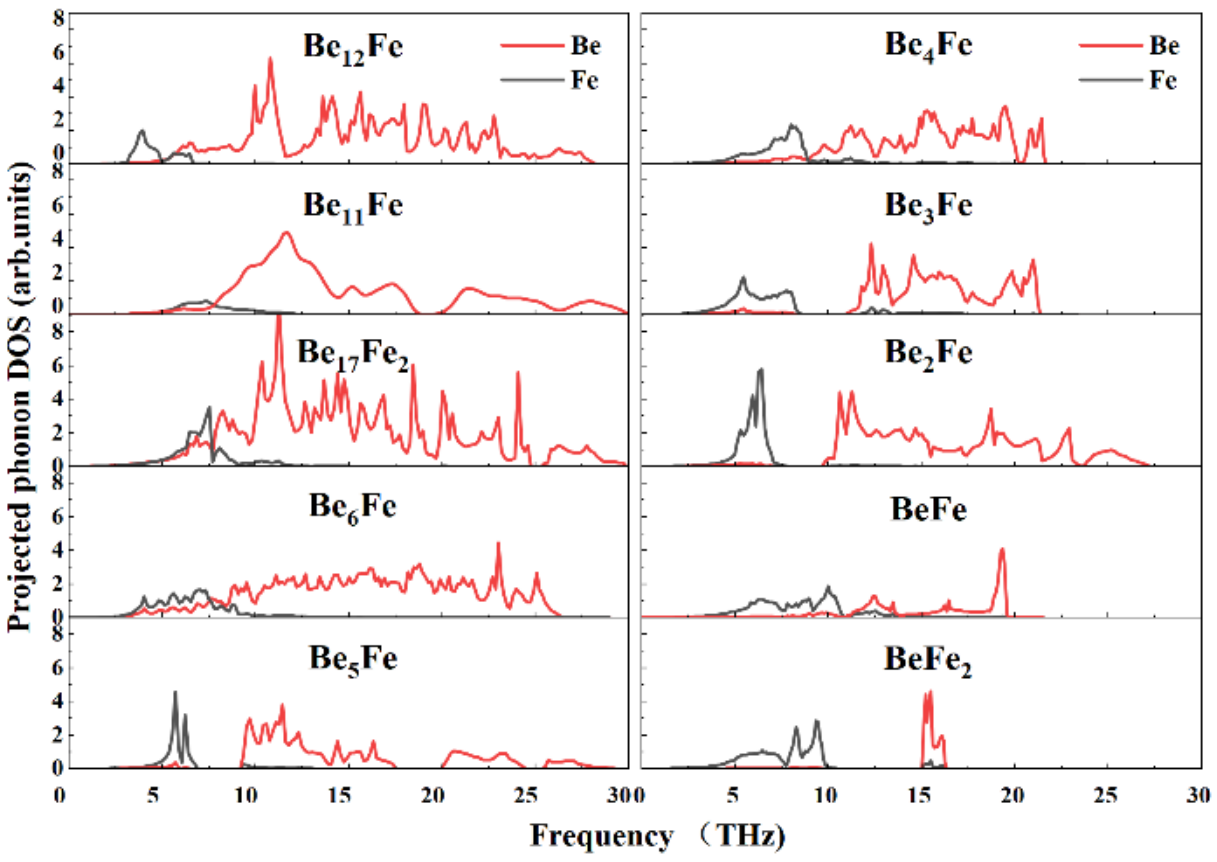

**Figure 5.** Projected phonon density of states of Be-Fe intermetallics at ambient pressure.

Notably, although the low-frequency phonon contribution increases significantly with increasing Fe content, the high-frequency vibrational region associated with Be remains clearly preserved in all compounds. The persistence of these high-frequency Be-dominated modes indicates that the formation of Be-Fe intermetallics does not destroy the intrinsically stiff vibrational framework of elemental Be. As discussed below, this feature plays an important role in determining the thermal and mechanical properties of the system.

To evaluate the thermodynamic behavior of Be-Fe intermetallics at finite temperatures, thermodynamic properties were calculated within the quasi-harmonic approximation (QHA). In this framework, the Helmholtz free energy is obtained from the sum of the ground-state electronic energy and the phonon free energy. Considering that most Be–Fe compounds exhibit a band gap or pseudogap near the Fermi level[27], the electronic free-energy contribution was expected to be relatively small within the temperature range investigated and was therefore neglected in the QHA calculations[45, 46]. We first calculated the Gibbs formation free energies of the five stable ambient-pressure intermetallics, $Be_{11}Fe$, $Be_{17}Fe_2$, $Be_4Fe$, $Be_3Fe$, and $Be_2Fe$. As shown in Figure. S2[44], all intermetallics maintain negative Gibbs formation free energies throughout the temperature range of 0-1500 K, confirming their thermodynamic stability at elevated temperatures.

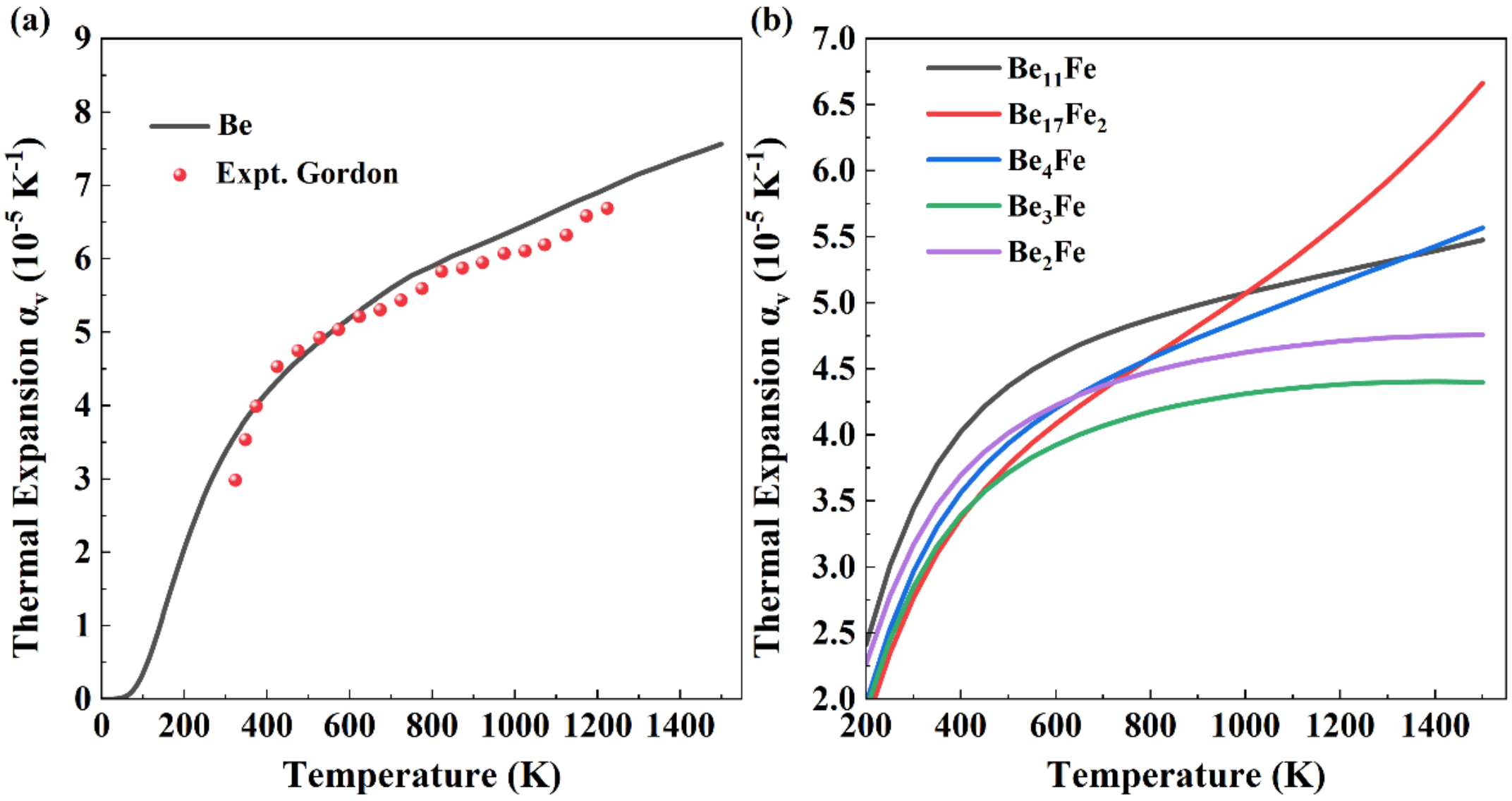

**Figure 6.** Volumetric thermal expansion coefficients (αv) of elemental Be and the five ambient-pressure stable phases.(a) Volumetric thermal expansion coefficient of Be; red circles denote the experimental data reported by Gordon et al.[47] (b) Volumetric thermal

expansion coefficients of $Be_{11}Fe$, $Be_{17}Fe_2$, $Be_4Fe$, $Be_3Fe$, and $Be_2Fe$.

In addition to thermodynamic stability, thermal response is a key factor governing the applicability of Be-based materials. Elemental Be is widely used in aerospace and nuclear technologies because of its low thermal expansion and relatively high heat capacity. Therefore, the volumetric thermal expansion coefficient ($\alpha_v$) and constant-pressure heat capacity ($C_p$) of elemental Be and the five stable Be-Fe intermetallics were investigated.

As shown in Figure 6(a), the calculated thermal expansion coefficient of elemental Be at 300 K is $3.34 \times 10^{-5}$ $K^{-1}$, in good agreement with experimental measurements, validating the reliability of the present calculations. More importantly, Fe incorporation reduces the thermal expansion coefficient over the entire temperature range, in contrast to many conventional alloying systems in which chemical substitution generally increases thermal expansion[48]. Instead, all stable Be-Fe intermetallics exhibit lower thermal expansion coefficients than elemental Be over the entire temperature range. This difference becomes increasingly pronounced at elevated temperatures. For example, at 1500 K, the thermal expansion coefficient of $Be_3Fe$ is only $4.32 \times 10^{-5}$ $K^{-1}$, considerably lower than the corresponding value of $7.58 \times 10^{-5}$ $K^{-1}$ for pure Be.

The reduced thermal expansion of the Be-Fe intermetallics can be rationalized by considering both their vibrational characteristics and elastic properties. As discussed above, although Fe introduces additional low-frequency vibrational states, the Be-dominated high-frequency phonon modes remain well preserved in all compounds, indicating that the stiff vibrational framework associated with Be is largely retained after compound formation. Furthermore, all stable Be-Fe intermetallics exhibit relatively low Grüneisen parameters throughout the investigated temperature range (Figure8 (a)), suggesting that lattice anharmonicity remains weak despite the incorporation of Fe. At the same time, Fe incorporation generally increases the bulk modulus (Table 2), making the lattice less susceptible to thermally induced volume expansion. Within the quasi-harmonic approximation, the thermal expansion coefficient is jointly governed by the phonon anharmonicity, heat capacity, and bulk modulus. Therefore, the combination of a preserved high-frequency Be vibrational framework, weak lattice anharmonicity, and enhanced incompressibility effectively suppresses thermal expansion. As a result, several Be-Fe intermetallics exhibit even lower thermal expansion coefficients than elemental Be while maintaining excellent thermal stability over a wide temperature range.

Compared with thermal expansion, the effect of Fe incorporation on the constant-pressure heat capacity is relatively modest. As shown in Figure. 7, all stable Be-Fe intermetallics exhibit temperature dependences similar to that of elemental Be, indicating that their heat capacities remain predominantly governed by lattice vibrations. At high temperatures, the calculated $C_p$ values of the compounds are slightly lower than that of pure Be. For instance, at 1500 K, elemental Be exhibits a heat capacity of approximately 31.2 J $mol^{-1}$ $K^{-1}$, whereas the stable Be-Fe intermetallics possess values close to 27.3 J $mol^{-1}$ $K^{-1}$. This reduction may be attributed to the redistribution of phonon states caused by Fe incorporation, which shifts part of the vibrational spectral weight toward lower frequencies and slightly weakens the contribution from high-frequency phonon modes.

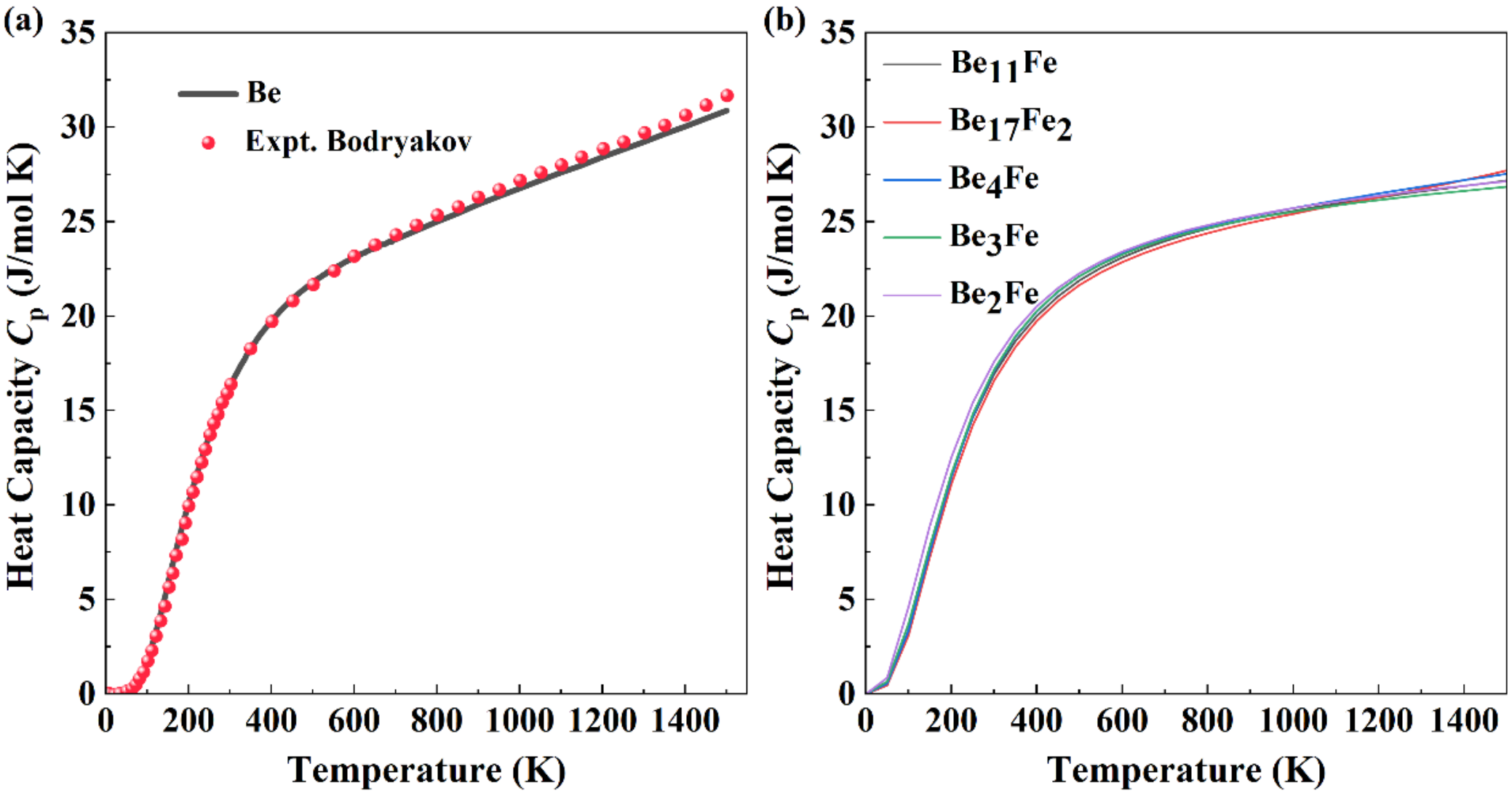

**Figure 7.** Constant-pressure heat capacities ($C_p$) of elemental Be and the five ambient-pressure stable phases. (a) Constant-pressure heat capacity of Be; red circles denote the experimental data reported by Bodryakov et al.[49] (b) Constant-pressure heat capacities of $Be_{11}Fe$, $Be_{17}Fe_2$, $Be_4Fe$, $Be_3Fe$, and $Be_2Fe$.

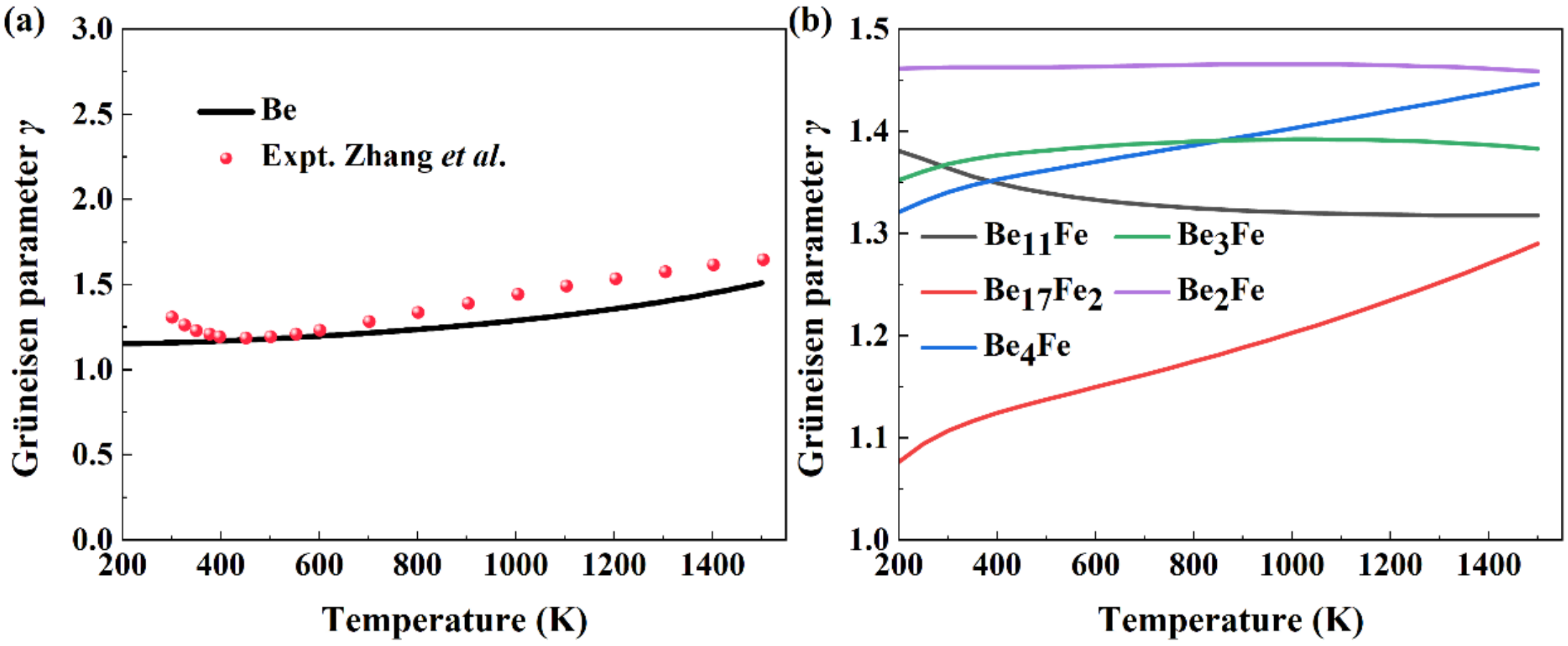

**Figure 8.** Grüneisen parameters of elemental Be and the five ambient-pressure stable

phases. (a) Grüneisen parameter of Be; red circles denote the experimental data reported by Zhang et al. [48]. (b) Grüneisen parameters of $Be_{11}Fe$, $Be_{17}Fe_2$, $Be_4Fe$, $Be_3Fe$, and $Be_2Fe$.

To further assess the anharmonicity of lattice vibrations, the Grüneisen parameters were also calculated. As shown in Figure. 8, elemental Be maintains relatively low Grüneisen parameters throughout the temperature range of 200-1500 K. Similarly, all stable Be-Fe intermetallics exhibit values below 1.5. Among them, $Be_{17}Fe_2$ possesses the smallest Grüneisen parameter, increasing only from 1.12 at 300 K to 1.28 at 1500 K.

These results indicate that Fe incorporation does not significantly enhance lattice anharmonicity. Instead, Be-Fe intermetallics retain predominantly quasi-harmonic vibrational behavior, characterized by a relatively weak sensitivity of phonon properties to temperature and volume changes. This observation is fully consistent with their low thermal expansion coefficients and further demonstrates that the Be-derived high-frequency vibrational framework remains remarkably robust at finite temperatures.

Overall, Fe incorporation enables Be-Fe intermetallics to achieve an attractive combination of low thermal expansion, relatively high heat capacity, and weak lattice anharmonicity, leading to excellent thermal stability over a wide temperature range. More importantly, several Be-Fe compounds exhibit even lower thermal expansion coefficients than elemental Be, demonstrating that Fe alloying can enhance rather than merely preserve the intrinsic thermophysical advantages of beryllium. These characteristics make Be-Fe intermetallics promising lightweight materials for high-temperature and extreme-environment applications.

In addition to its excellent thermal properties, elemental Be is well known for its high specific stiffness and large elastic modulus. Therefore, its mechanical behavior represents another key criterion for evaluating the application potential of Be-based materials. To systematically investigate the influence of Fe incorporation on the mechanical properties of Be, the elastic constants and derived mechanical parameters of a series of Be-Fe intermetallics, including both stable and representative metastable phases, were calculated using the energy-strain method. The calculated second-order elastic constants at 0 K are summarized in Table 1. For elemental Be, the calculated values agree well with the experimental data reported by Migliori et al.[50], confirming the reliability of the present computational approach.

All calculated elastic constants satisfy the mechanical stability criteria corresponding to their crystal symmetries, confirming the mechanical stability of these intermetallics at zero temperature[51]. Meanwhile, several compounds exhibit pronounced elastic anisotropy. For example, in the tetragonal BeFe and $BeFe_2$ phases, $C_{33}$ is significantly smaller than $C_{11}$, revealing markedly different deformation resistances along different crystallographic directions. Further analysis using the universal anisotropy index ($A^U$)[52]and the Log-Euclidean anisotropy index ($A^L$)[53] shows that Fe-rich phases generally possess stronger elastic anisotropy. In particular, the $A^U$ values of BeFe and $BeFe_2$ reach 1.03 and 1.80, respectively. By contrast, Be-rich phases exhibit relatively weak anisotropy, although noticeable fluctuations remain among different compositions, reflecting the influence of local coordination environments and crystal-structure topology on the elastic response.

**Table 1.** Calculated second-order elastic constants (GPa) of the stable and metastable Be–Fe intermetallics. Experimental data reported by Migliori et al[50]. are also included for comparison.

| Phase | $C_{11}$ | $C_{12}$ | $C_{13}$ | $C_{15}$ | $C_{22}$ | $C_{23}$ | $C_{25}$ | $C_{33}$ | $C_{35}$ | $C_{44}$ | $C_{46}$ | $C_{55}$ | $C_{66}$(GPa) |
|---|---|---|---|---|---|---|---|---|---|---|---|---|---|
| **Be** | 308.23 | 27.73 | 15.16 | | | | | 367.07 | | 163.57 | | | |
| **Be(Expt.)** | 293.6 | 26.8 | 14.0 | | | | | 356.7 | | 162.2 | | | |
| $Be_{12}Fe$ | 347.85 | 17.41 | 36.86 | | | | | 325.93 | | 134.42 | | | 114.79 |
| $Be_{11}Fe$ | 352.61 | 19.15 | 36.65 | | | | | 310.58 | | 152.39 | | | 153.33 |
| $Be_{17}Fe_2$ | 295.11 | 82.41 | 34.63 | | | | | 361.70 | | 85.13 | | | |
| $Be_5Fe$ | 349.47 | 60.31 | 47.61 | | | | | 369.88 | | 133.83 | | | |
| $Be_4Fe$ | 314.67 | 91.63 | 47.50 | 91.63 | 72.26 | 47.50 | 72.26 | 348.55 | 131.17 | 140.47 | 314.67 | 314.67 | 314.67 |
| $Be_3Fe$ | 374.77 | 49.55 | 79.83 | | 389.90 | 69.40 | | 351.78 | | 126.82 | | 163.53 | 127.90 |
| $Be_2Fe$ | 368.28 | 58.21 | 58.19 | | | | | 379.01 | | 139.78 | | | |
| **BeFe** | 350.11 | 122.02 | 151.38 | | | | | 290.95 | | 222.02 | | | 199.73 |
| $BeFe_2$ | 399.07 | 128.52 | 200.31 | | | | | 267.26 | | 216.57 | | | 194.74 |

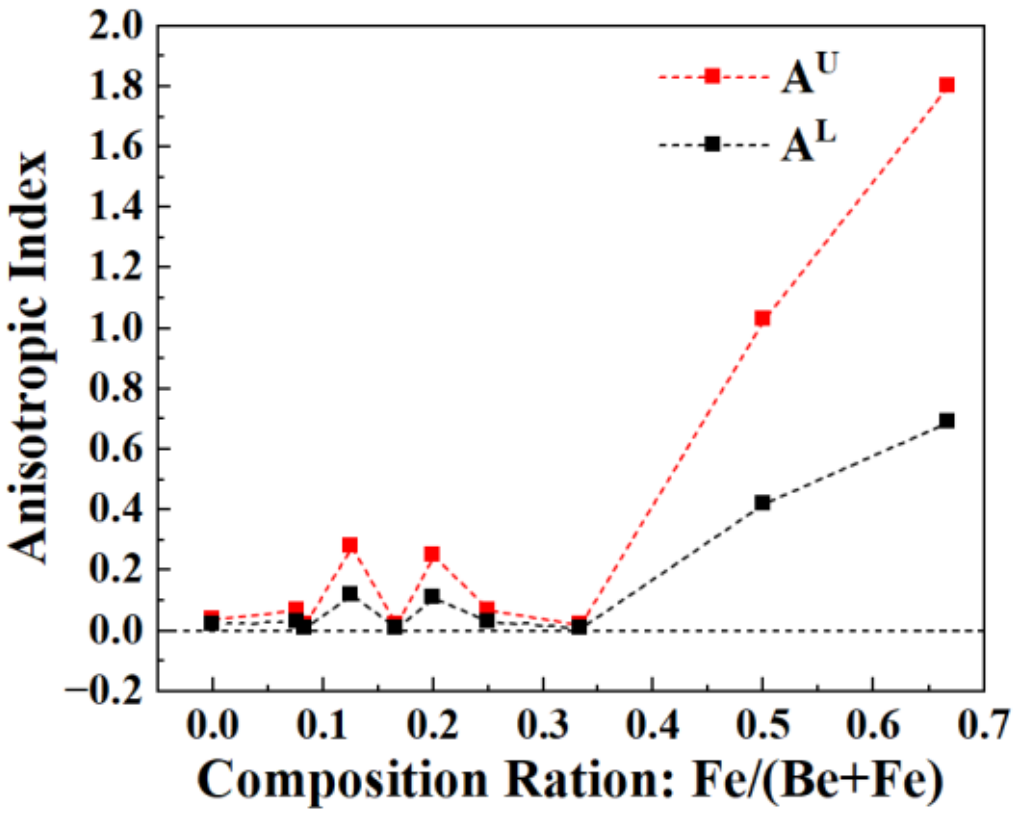

**Figure 9.** Elastic anisotropy indices of Be-Fe intermetallics with different Fe contents. Red squares represent the universal anisotropy index ($A^U$), while black squares represent the Log-Euclidean anisotropy index ($A^L$).

The calculated elastic moduli are summarized in Table 2. Overall, the mechanical properties of Be-Fe intermetallics exhibit a clear compositional dependence, although different elastic parameters do not follow a simple monotonic trend. Among them, the bulk modulus ($B$) generally increases with increasing Fe content. For example, the bulk moduli of BeFe and $BeFe_2$ reach 204.30 GPa and 237.60 GPa, respectively, both substantially exceeding that of pure Be. Consequently, Fe-rich phases display stronger resistance to volume compression and enhanced rigidity against densification.

In contrast, the shear modulus ($G$) and Young’s modulus ($E$) are more sensitive to local structural characteristics and do not exhibit a simple composition-dependent trend. Among all investigated intermetallics, BeFe possesses the highest Young’s modulus of 365.54 GPa together with a remarkably large shear modulus of 152.33 GPa, approaching values reported for some superhard materials[54]. Such a combination of large $G$ and $E$ demonstrates exceptional resistance to both shear deformation and elastic strain. Most other Be-Fe intermetallics also maintain Young’s moduli above 300 GPa, highlighting their generally high structural stiffness. This behavior differs markedly from that of $Be_{12}Ti$, whose Young’s modulus decreases dramatically to only 118.83 GPa after Ti incorporation[55], significantly lower than that of pure Be.

**Table 2.** Polycrystalline bulk modulus ($B$), shear modulus ($G$), Young’s modulus ($E$) (all in GPa), Poisson’s ratio ($v$), and Pugh ratio ($B/G$) of the stable and metastable Be-Fe intermetallics obtained using the Voigt-Reuss-Hill approximation. The third row lists the experimental data reported by Migliori et al[50].

| **Phase** | $B$ | $G$ | $E$ | $\nu$ | $B/G$ |
|---|---|---|---|---|---|
| **Be** | 122.53 | 154.68 | 326.42 | 0.06 | 0.79 |
| **Be (Expt.)** | 116.80 | 150.10 | 315.20 | 0.05 | 0.78 |
| $\mathbf{Be_{12}Fe}$ | 133.76 | 137.79 | 307.71 | 0.12 | 0.97 |
| $\mathbf{Be_{11}Fe}$ | 133.33 | 152.94 | 331.92 | 0.09 | 0.87 |
| $\mathbf{Be_{17}Fe_2}$ | 139.43 | 105.84 | 253.38 | 0.20 | 1.32 |
| $\mathbf{Be_5Fe}$ | 153.31 | 143.02 | 327.30 | 0.14 | 1.07 |
| $\mathbf{Be_4Fe}$ | 156.09 | 119.00 | 284.65 | 0.20 | 1.31 |
| $\mathbf{Be_3Fe}$ | 168.22 | 143.82 | 335.76 | 0.17 | 1.17 |
| $\mathbf{Be_2Fe}$ | 162.73 | 149.42 | 343.22 | 0.15 | 1.09 |
| **BeFe** | 204.30 | 152.33 | 365.54 | 0.21 | 1.34 |
| $\mathbf{BeFe_2}$ | 237.60 | 137.14 | 331.33 | 0.27 | 1.73 |

Unlike Ti alloying, Fe incorporation does not substantially weaken the rigidity of the Be framework. Most Be-Fe intermetallics retain relatively high shear and Young’s moduli after compound formation, preserving the exceptional stiffness characteristic of elemental Be. Consistent with the phonon analysis discussed above, high-frequency Be-dominated vibrational modes remain clearly visible throughout the entire composition range. The coexistence of large elastic moduli and persistent high-frequency vibrational modes demonstrates that key thermal and mechanical characteristics associated with the Be framework are largely maintained after Fe incorporation.

The Poisson’s ratio ($\nu$) and Pugh’s ratio ($B/G$) were further analyzed to evaluate the ductility of these intermetallics. Except for $Be_{11}Fe$, all investigated phases exhibit larger Poisson’s ratios than pure Be, reflecting an enhanced ability to accommodate lateral deformation. Nevertheless, although the $B/G$ ratio generally increases with Fe content, all calculated values remain below the empirical brittle-to-ductile transition criterion of 1.75. Fe therefore improves the stiffness and compressive resistance of the system without fundamentally altering the intrinsically brittle nature of Be-based materials.

Based on the calculated elastic constants, the Debye temperatures and minimum lattice thermal conductivities were further estimated. The minimum lattice thermal conductivity ($\kappa L_\mathrm{min}$) was evaluated using both the Clarke[56,57] and Cahill[58,59] models. In the Clarke model, $\kappa L_\mathrm{min}$ is expressed by Eq. (1),

$$\kappa L_\min = 0.87 k_B \left( \frac{N_A m \rho}{M} \right)^{\frac{2}{3}} \left( \frac{E}{\rho} \right)^{\frac{1}{2}}$$

whereas the Cahill model estimates $\kappa L_\min$ from the longitudinal and transverse sound velocities according to Eq. (2),

$$\kappa L_\min = \frac{k_B}{2.48} \left( \frac{m}{V} \right)^{\frac{2}{3}} \left( v_l + 2v_t \right)$$

where $V$ is the unit-cell volume and $v_l$ and $v_t$ denote the longitudinal and transverse sound velocities, respectively.

Figure 10 present the calculated Debye temperatures and minimum lattice thermal conductivities of Be-Fe intermetallics with different Fe concentrations. Both quantities decrease overall with increasing Fe content. Since the Debye temperature is directly related to the average sound velocity, its reduction corresponds to a gradual lowering of the characteristic phonon frequencies in the system. A similar trend is observed for the estimated minimum lattice thermal conductivity. Owing to the structural diversity among different compositions, the dependence of Debye temperatures on composition deviates from a simple monotonic function. Nevertheless, a modified exponential model captures the overall trend reasonably well.

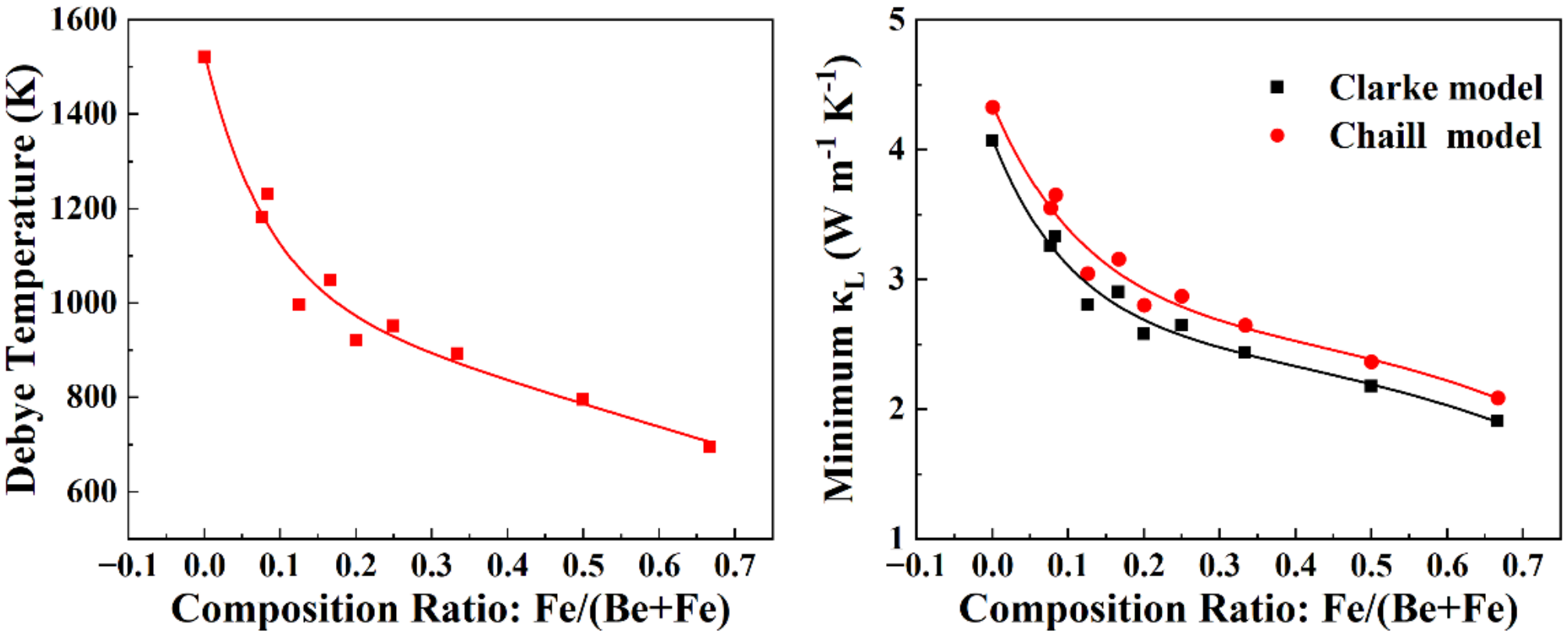

**Figure 10.** Debye temperatures and estimated minimum lattice thermal conductivities of Be-Fe intermetallics with different Fe contents.

To further understand the mechanical behavior under extreme conditions, the pressure-dependent elastic properties of representative compounds were investigated, including the Be-rich phases $Be_{12}Fe$, $Be_{11}Fe$, and $Be_{17}Fe_2$, as well as the mechanically prominent intermediate and Fe-rich phases $Be_3Fe$, $Be_2Fe$, and $BeFe_2$. Increasing pressure continuously shortens interatomic distances and strengthens interatomic interactions (Figure 11). As a result, the bulk modulus, shear modulus, and Young’s modulus of all compounds increase monotonically throughout the investigated pressure range.

A notable exception is $Be_2Fe$, which undergoes a first-order structural phase transition near 73 GPa. Although the transition is accompanied by a distinct volume collapse, the elastic moduli evolve relatively smoothly across the transition, indicating that the overall mechanical rigidity remains largely preserved.

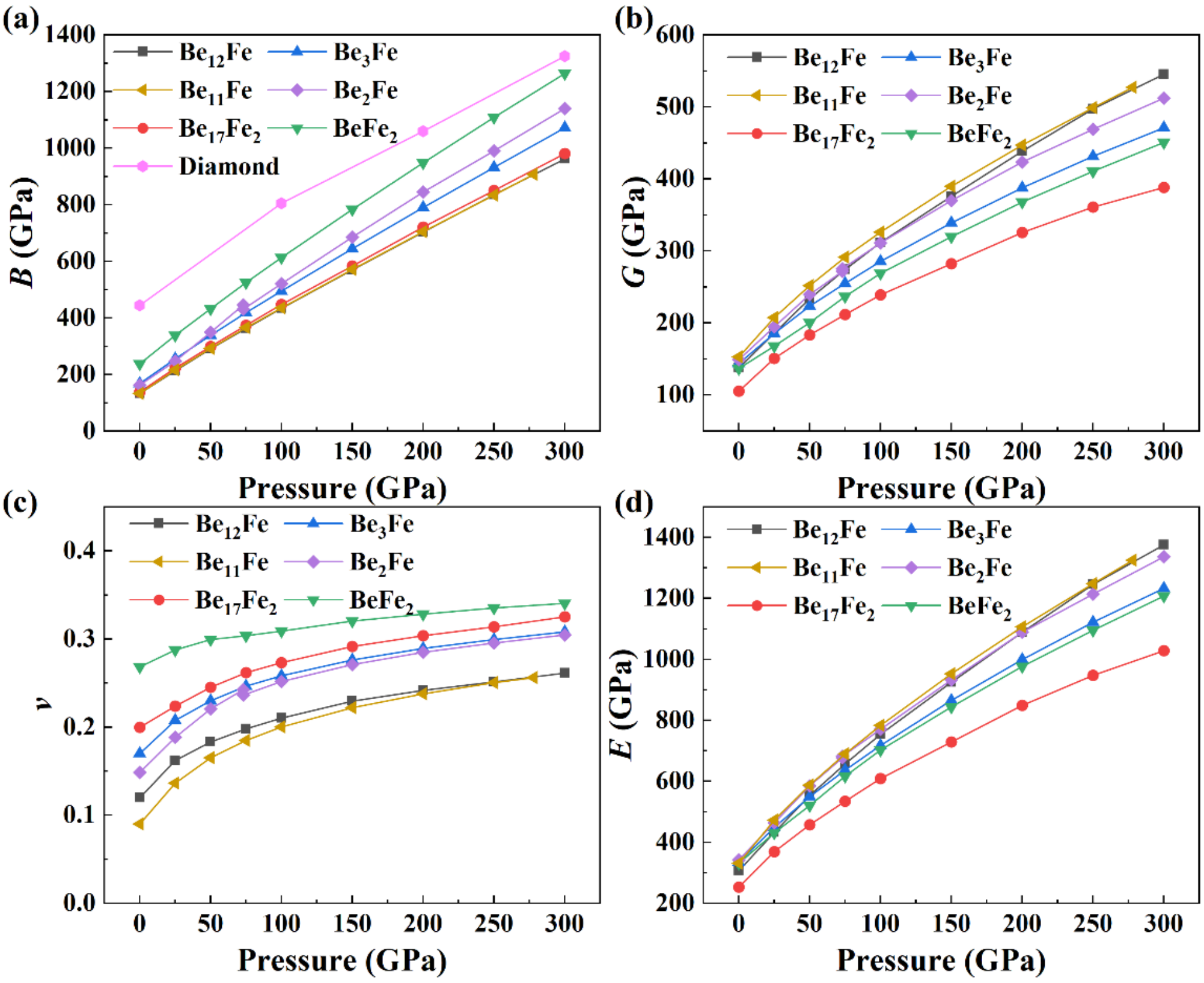

**Figure 11.** Pressure dependence of the elastic moduli of $Be_{12}Fe$, $Be_{11}Fe$, $Be_{17}Fe_2$, $Be_3Fe$, $Be_2Fe$, and $BeFe_2$. (a) Bulk modulus, Diamond data are taken from Núñez Valdez *et al*[60]. [61].; (b) Shear modulus; (c) Poisson’s ratio; (d) Young’s modulus.

Significant differences emerge among various compositions under compression. The Be-rich phases $Be_{12}Fe$, $Be_{11}Fe$, and $Be_{17}Fe_2$ exhibit similar bulk moduli throughout the investigated pressure range, all reaching approximately 980 GPa at 300 GPa. Their nearly identical compressional responses imply that the mechanical behavior remains predominantly governed by the Be framework. In contrast, the bulk modulus of the Fe-rich phase $BeFe_2$ reaches 1265 GPa at 300 GPa, approaching the value reported for diamond under comparable pressure conditions (~1300 GPa)[60]. Although bulk modulus should not be directly equated with hardness, such an exceptionally high value nevertheless indicates an outstanding resistance to volumetric compression under extreme pressure conditions.

The shear response exhibits a more pronounced compositional dependence. As pressure increases, the shear modulus of $Be_{17}Fe_2$ becomes significantly lower than those of other Be-rich intermetallics, causing its $B/G$ ratio to exceed the brittle-to-ductile transition threshold at approximately 74 GPa (Figure 12). Consequently, $Be_{17}Fe_2$ becomes increasingly susceptible to shear deformation and gradually evolves from a strongly brittle material toward a relatively more ductile one. A similar tendency is observed for $Be_{12}Fe$, whose $B/G$ ratio continuously increases under compression, revealing a moderate pressure-induced enhancement of ductility.

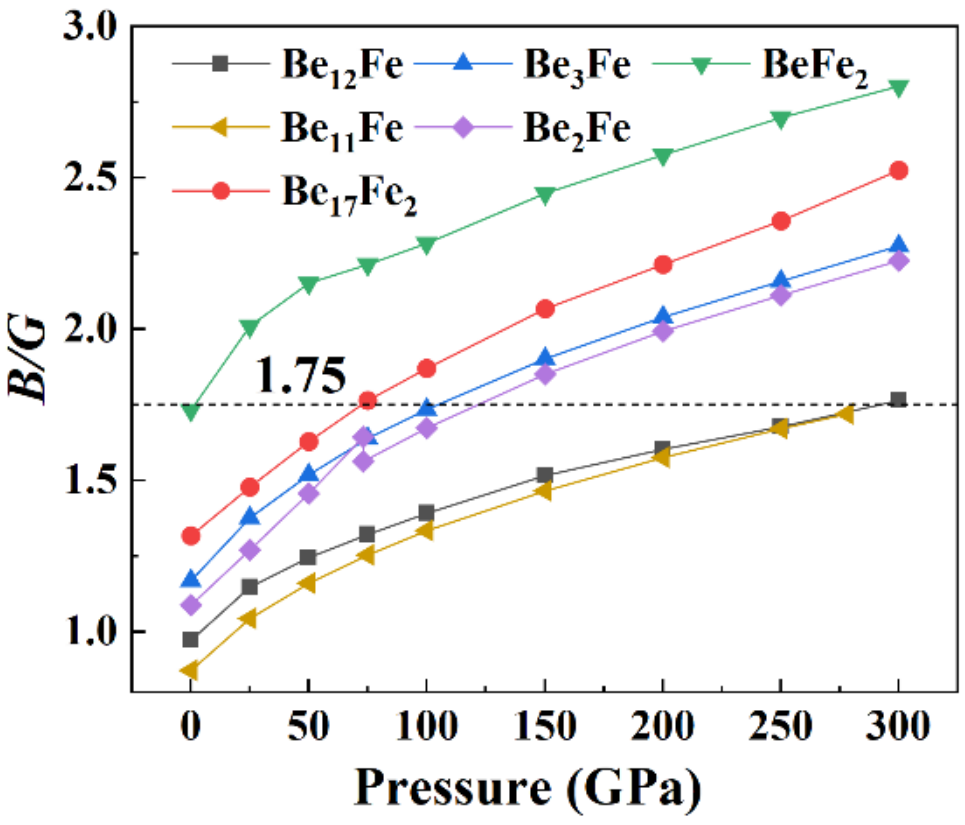

**Figure 12.** Pressure dependence of the Pugh ratio ($B/G$) for $Be_{12}Fe$, $Be_{11}Fe$, $Be_{17}Fe_2$, $Be_3Fe$, $Be_2Fe$, and $BeFe_2$.

Particularly noteworthy is the anomalously strong stiffening effect observed in $Be_{12}Fe$. Although its Young’s modulus is not especially remarkable at ambient pressure, it increases more rapidly than those of the other investigated compounds upon compression, reaching approximately 1377 GPa at a pressure of 300 GPa. Meanwhile, the formation enthalpy of $Be_{12}Fe$ gradually approaches the convex hull with increasing pressure. The concurrent enhancement in stiffness and thermodynamic competitiveness makes $Be_{12}Fe$ a particularly intriguing Be-rich candidate phase under extreme compression and worthy of further investigation.

## Conclusion

In summary, crystal structure prediction combined with first-principles calculations was employed to systematically investigate the structural stability, thermodynamic properties, and mechanical behavior of Be-Fe intermetallics over the pressure range of 0-300 GPa. A rich pressure-dependent phase diagram was established, revealing several pressure-stabilized compounds and a first-order structural transition of $Be_2Fe$ from the $P6_3/mmc$ phase to the $Fd\bar{3}m$ phase at approximately 73 GPa. Most Be-Fe intermetallics retain their structural frameworks throughout compression, indicating remarkable structural robustness under high pressure. Importantly, Fe incorporation provides an effective route to enhance the mechanical performance of Be-based materials while retaining their favorable thermal characteristics. The Be–Fe intermetallics exhibit low thermal expansion, weak lattice anharmonicity, and good thermal stability over a wide temperature range, while their mechanical rigidity and resistance to volumetric compression are generally enhanced with increasing Fe content. In particular, the bulk modulus of $BeFe_2$ reaches 1265 GPa at 300 GPa, approaching that of diamond under comparable pressure, highlighting its exceptional resistance to compression under extreme conditions.

Overall, the combination of the low atomic mass of Be and the enhanced mechanical rigidity introduced by Fe makes Be–Fe intermetallics promising candidates for lightweight materials operating under extreme pressure conditions. These results provide a comprehensive understanding of the pressure-dependent phase stability and physical properties of Be–Fe intermetallics and offer theoretical guidance for developing lightweight, mechanically robust Be-based materials for extreme environments.

## Data availability

The data that support the findings of this study are available from the corresponding author upon reasonable request.

## Competing interests

The authors declare no competing interests.

## Acknowledgments

This work was supported by National Key R&D Program of China under Grant No. 2021YFB3802300, the NSAF under Grant Nos. U1730248, the National Natural Science Foundation of China under Grant No. 12074274, and the Foundation of National key Laboratory of shock wave and Detonation physics under Grant No. 2023JCJQLB05401. Part of the calculations were performed using the resources provided by the center for Comput. Mater. Sci. (CCMS) at Tohoku University, Japan.

## Author Contribution

Qi-Dong Hao: Calculation, Analysis, Writing, Original draft preparation. Hao Wang: Analysis, Validation. Hong-Xing Song: Analysis, Validation. Xiang-Rong Chen: Writing, Reviewing and Editing, Fund. Hua Y. Geng: Idea conceiving, Project design, Writing, Reviewing and Editing, Fund.

# Supplementary Information For

# High-Pressure Structural Evolution, Thermodynamic Behavior, and Mechanical Properties of Be-Fe Intermetallics

Qi-Dong Hao[1, 2], Hao Wang[1], Hong-Xing Song[1], Xiang-Rong Chen[3]*, Hua Y. Geng[1, 4*]

*[1] National Key Laboratory of Shock Wave and Detonation Physics, Institute of Fluid Physics, China Academy of Engineering Physics, Mianyang, Sichuan 621900, P. R. China;*

*[2] School of Physics and Engineering, Henan University of Science and Technology, Luoyang, 471023, China*

*[3] College of Physics, Sichuan University, Chengdu 610065, P. R. China;*

*[4] HEDPS, Center for Applied Physics and Technology, and College of Engineering, Peking University, Beijing 100871, P. R. China;*

* *Corresponding authors. E-mail: s102genghy@caep.cn; xrchen@scu.edu.cn*

# Supplementary Figures

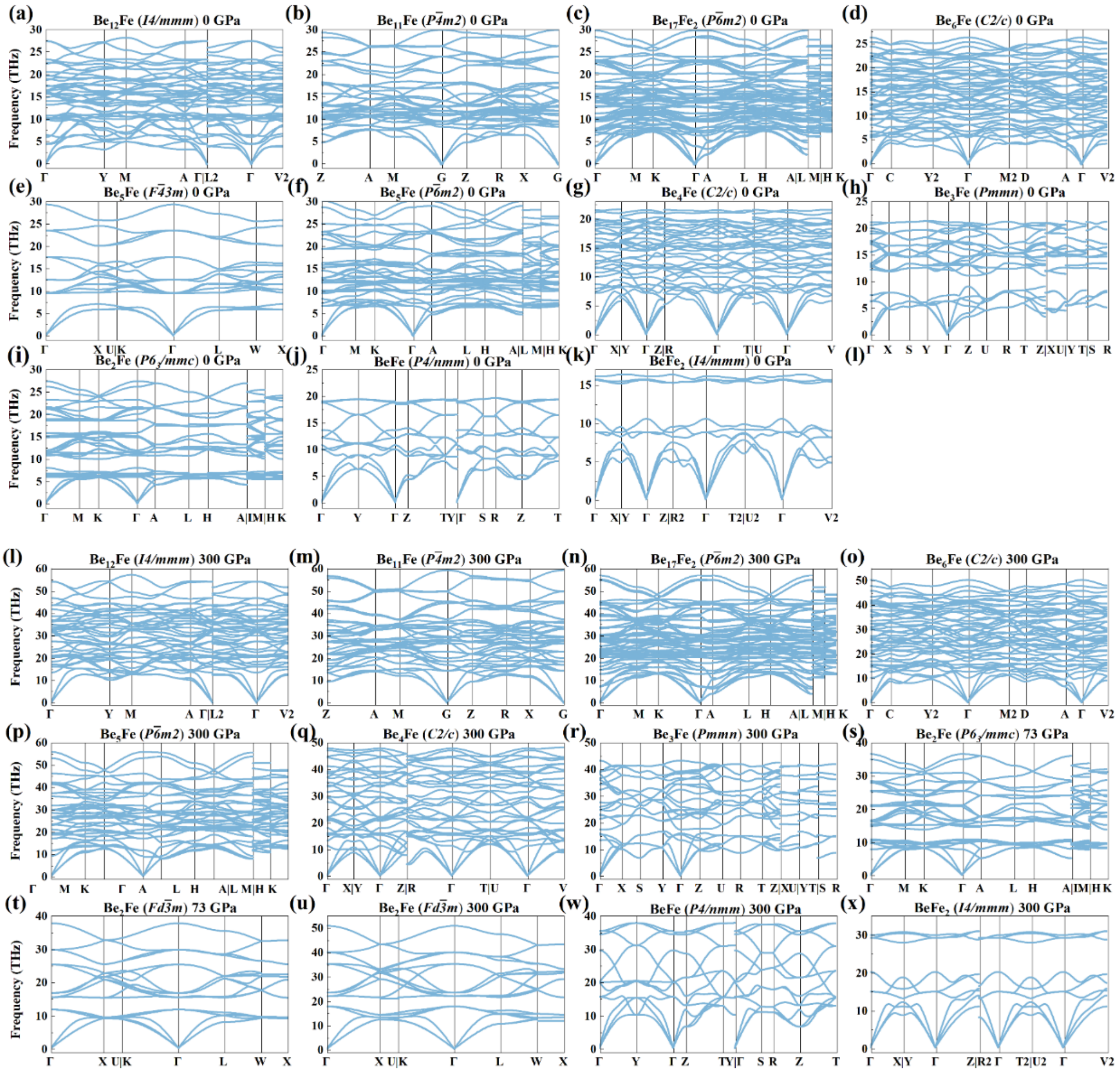

**Figure S1.** Phonon dispersion curves of Be–Fe intermetallic compounds. (a–k) Phonon dispersions of the corresponding structures at 0 GPa; (l–r) and (u–x) phonon dispersions at 300 GPa; (s) and (t) phonon dispersions of the $P6_3/mmc$ and $Fd\bar{3}m$ phases of $Be_2Fe$ at 73 GPa, respectively. Some data are taken from Reference[1].

The formation free energy generally decreases with increasing Fe content, indicating that Fe incorporation enhances the thermodynamic driving force for compound formation. Nevertheless, the convex-hull results demonstrate that only a limited number of Fe-rich phases become thermodynamically stable. This observation suggests that phase stability in the Be–Fe system is governed not only by the overall bonding strength but also by local coordination environments and crystal structural topology.

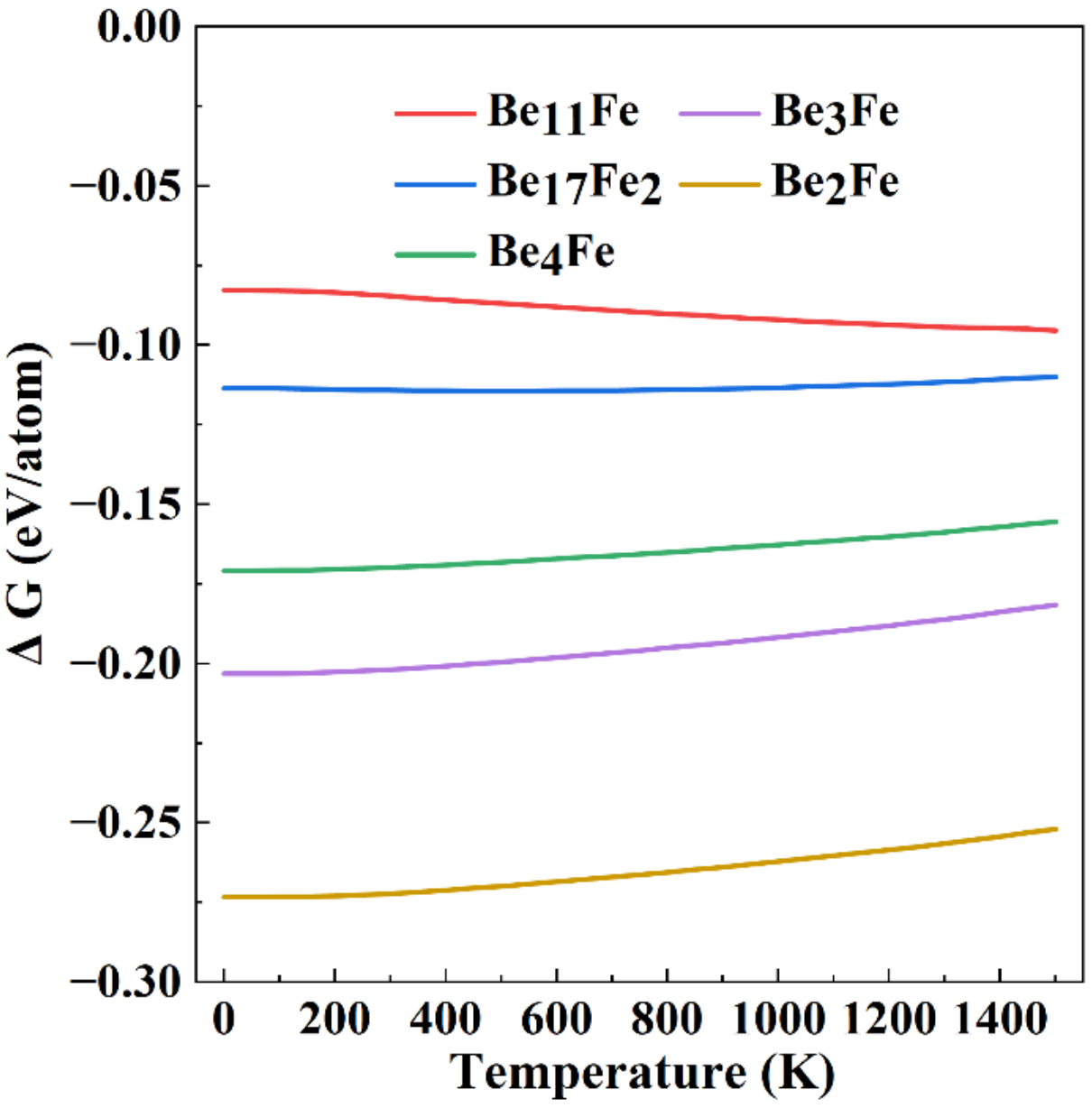

**Figure S2.** Formation Gibbs free energies of the five ambient-pressure stable phases, $Be_{11}Fe$, $Be_{17}Fe_2$, $Be_4Fe$, $Be_3Fe$, and $Be_2Fe$. The ground-state structures of elemental Be and Fe are *hcp* and *bcc*, respectively, throughout the temperature range of 0-1500 K.

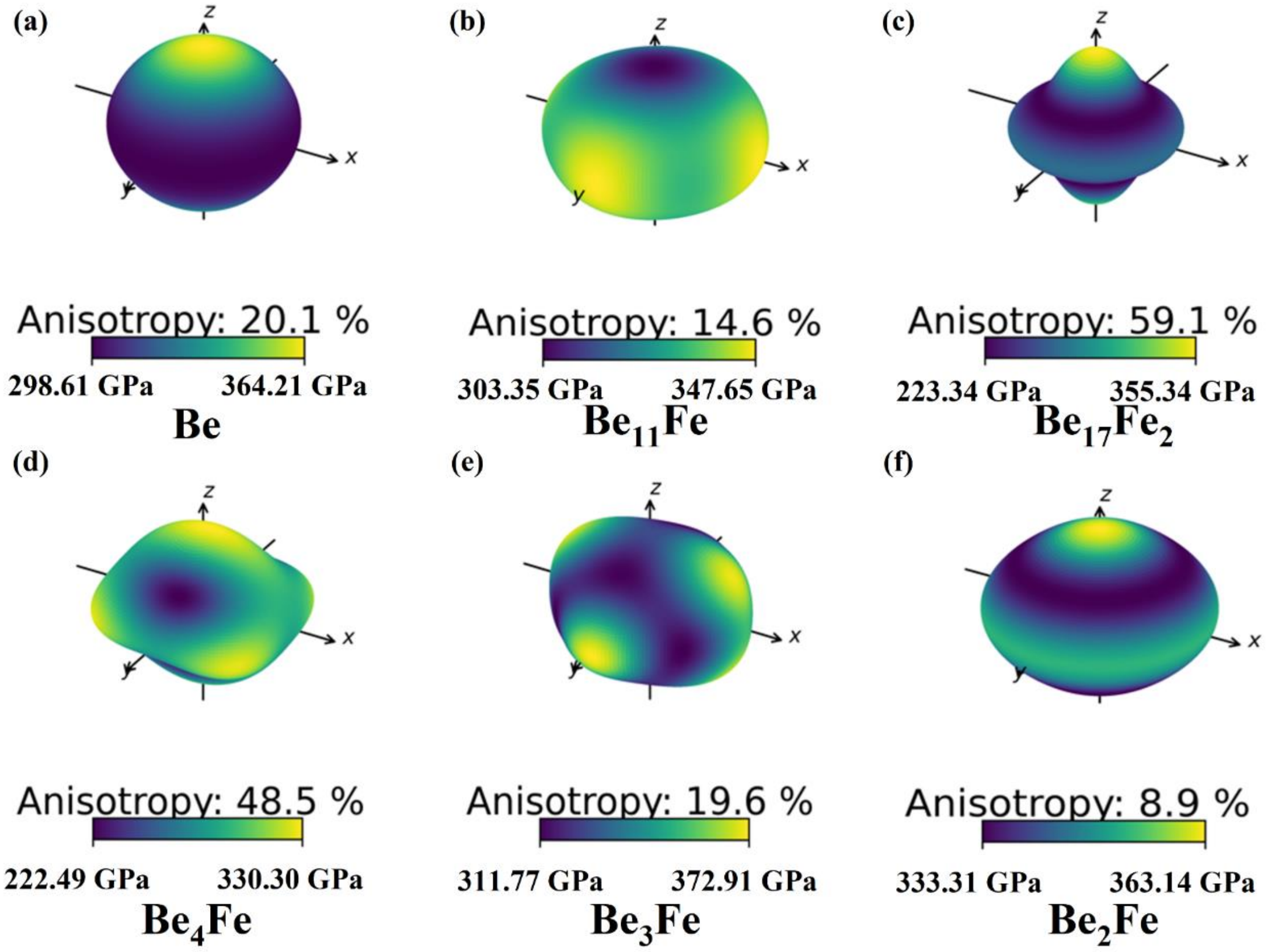

**Figure S3.** Three-dimensional single-crystal Young’s modulus surfaces of elemental Be and the five stable phases ($Be_{11}Fe$, $Be_{17}Fe_2$, $Be_4Fe$, $Be_3Fe$, and $Be_2Fe$). Darker regions correspond to larger Young’s moduli along the corresponding crystallographic directions.

To examine the possible pressure-induced structural transition of elemental Be, we compared the enthalpies of hcp and bcc Be using the same computational settings and pseudopotentials as those adopted for the Be–Fe system. As shown in Fig. S4, the enthalpy difference[ΔH=H(bccBe)-H(hcpBe)] remains positive over 0–350 GPa, indicating that hcp Be remains energetically favored within the investigated pressure range. Therefore, hcp Be was used as the reference phase for calculating the formation enthalpies of the Be–Fe intermetallics throughout the pressure range considered in this work.

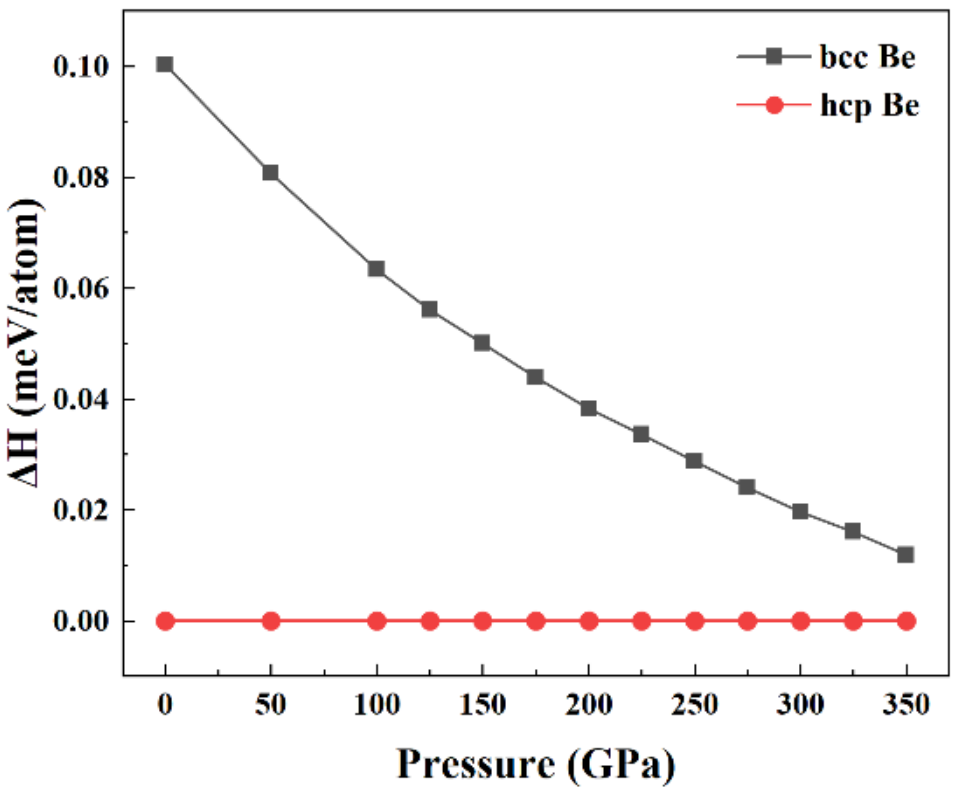

**Figure S4.** Enthalpy difference between bcc and hcp Be as a function of pressure in the range of 0–350 GPa.

# Supplementary Tables

**Table S1.** Structural information for the high-pressure stable phase of $Be_2Fe$ and the $Be_6Fe$ phase.

| Phase | Lattice parameters (Å) | Atom | Wyckoff site | Atomic coordinates (fractional) |
| --- | --- | --- | --- | --- |
| **$Be_6Fe$-$C2/c$** | a = 6.027 | Be | 8f | 0.760 0.553 0.375 |
| | b = 5.772 | | 8f | 1.477 0.340 0.918 |
| | c= 9.587 | | 8f | 0.494 0.293 0.355 |
| | α = γ = 90.000 | Fe | 4e | 1.000 0.562 0.750 |
| | β =137.670 | | | |
| **$Be_2Fe$-$Fd\overline{3}m$** | a = b = c | Be | 16d | -0.375 -0.375 -0.375 |
| **(73 GPa)** | =5.380<br>$\alpha = \beta = \gamma =$ 90.000 | Fe | 8a | 0.000 -0.500 -0.500 |

## Supplementary references